\documentclass[conference]{IEEEtran}
\usepackage[T1]{fontenc}
\usepackage{cite}
\usepackage{balance}
\usepackage{amsmath,amssymb,amsthm,booktabs,multirow,graphicx,microtype,url}
\usepackage{algorithm}
\usepackage{algpseudocode}
\usepackage[hidelinks,breaklinks]{hyperref}
\usepackage{graphicx}
\usepackage{textcomp}
\usepackage{xcolor}

\newcommand{\F}{\mathbb F}

\newcommand{\wt}{\operatorname{wt}}

\newcommand{\rr}[2]{[#1\!:\!#2]}

\newtheorem{proposition}{Proposition}

\def\BibTeX{{\rm B\kern-.05em{\sc i\kern-.025em b}\kern-.08em
    T\kern-.1667em\lower.7ex\hbox{E}\kern-.125emX}}
\begin{document}

\title{Spectrally Optimized Subinterval Trace Codes}

\author{\IEEEauthorblockN{Majid Nasiri Khormuji}
\IEEEauthorblockA{\textit{} \\
\textit{1Finity Inc.}\\
Kawasaki, Japan \\
majid.n.k@ieee.org}
\and
\IEEEauthorblockN{Reza Dianat}
\IEEEauthorblockA{\textit{Department of Electrical Engineering} \\
\textit{Persian Gulf University}\\
Bushehr, Iran \\
dianat@pgu.ac.ir}
}

\maketitle

\begin{abstract}
	We construct binary linear codes by selecting subintervals of an ordered trace-sequence basis. The number of intervals and their endpoints determine the generator matrix, allowing minimum distance and low-weight multiplicities to be optimized in succession. We count the admissible interval selections exactly and quantify their reduction relative to unrestricted row selection; optional sparse linear combinations extend the construction. Four explicit length-$128$ codes of dimensions $23$, $32$, $96$, and $112$ attain the minimum distances of the evaluated Magma best-known linear code (BKLC) representatives while reducing minimum-weight multiplicities by $48.5$--$91.3$\%. Over the binary-input additive white Gaussian noise channel, the pure five-interval $[128,32,36]$ code achieves approximately $30$\% lower measured block error rate at $1$~dB than BKLC under identical order-$4$ ordered-statistics decoding and outperforms the evaluated 5G polar benchmark.
\end{abstract}

\begin{IEEEkeywords}
	Trace sequences, parametric code construction, interval optimization, weight spectrum, short linear codes.
\end{IEEEkeywords}

\section{Introduction}
Short binary linear codes are important in communication systems constrained by latency and reliability. Minimum Hamming distance is a fundamental measure of error-correction capability, but it does not fully determine finite-length performance: codes with identical length, dimension, and distance can have very different low-weight multiplicities. Controlling the weight distribution is therefore an important consideration in code design~\cite{macwilliams,sason06}.

Trace sequences provide an algebraic basis for constructing binary linear codes through finite-field Fourier representations. Related trace representations have been studied for quasi-cyclic subcodes~\cite{belfiore}. Suitable selections of these sequences can attain the minimum distances of best-known codes while reducing the number of low-weight codewords.

Arbitrary trace-row selection entails a combinatorially large search, particularly at moderate code rates. It also provides little structure for describing candidate generators or varying them systematically. The ordering of the trace basis by cyclotomic cosets offers a more restricted family: groups of consecutive rows can be selected through their endpoints rather than by specifying each row independently.

We consider subinterval trace codes whose generators consist of a small number of such groups. The interval boundaries determine which coefficient directions are retained, while complete or partial coset blocks permit both cyclic and noncyclic constructions. This restriction reduces the number of candidates without assuming that adjacent cosets have intrinsically superior distance properties. Minimum distance and the Hamming-weight spectrum are optimized over the resulting family; sparse row combinations provide an optional refinement.

The construction gives an explicit parameterization of the generator matrix and an exact count of admissible interval selections relative to unrestricted row selection. Using one length-$128$ trace basis, we specify four codes of dimensions $23$, $32$, $96$, and $112$. Each matches the minimum distance of an evaluated Magma best-known linear code (BKLC) representative~\cite{magma}, with $48.5$--$91.3$\% fewer minimum-weight codewords. For the dimension-$32$ code, measured block error rates under ordered-statistics decoding~\cite{osd} improve on those of the evaluated BKLC and a 5G polar benchmark~\cite{ts38212,niu_chen,talvardy}.

Section~\ref{sec:tr} defines the construction, Section~\ref{sec:opt} develops the distance-first search and counts the interval configurations, and Section~\ref{sec:c128} gives the explicit length-$128$ codes. Section~\ref{sec:per} presents the decoding comparisons, followed by conclusions in Section~\ref{sec:con}.

\section{Subinterval Trace-Code Construction}\label{sec:tr}
The trace basis is ordered by binary cyclotomic cosets. Rows within a coset have the same finite-field Fourier support and span its coefficient space. Complete coset blocks generate cyclic subspaces, whereas partial blocks also permit noncyclic codes. Arbitrary selection among these rows, however, entails a combinatorially large search.

We restrict row selection to a small number of contiguous subintervals. Their endpoints specify the generator matrix and define a structured family for distance and weight-distribution optimization. Here the Fourier support of a trace sequence should not be confused with the Hamming-weight spectrum of a code: the latter is our optimization criterion. Sparse linear combinations of basis rows are considered separately as refinements of the interval construction.

\subsection{Trace-Sequence Basis}
Let $N$ be an odd number and $\omega_N$ be a primitive $N$th root of unity over a binary extension field. Define binary cyclotomic cosets $C_j$ modulo $N$ that partition the set $\{0,1,\ldots,N-1\}$ as 

\begin{align}\label{eq:cyc}
	C_j=\{j2^s\mod N |\ 0\leq s < e_j\},\nonumber\\
	e_j=\min \{r: r > 0,\ j2^r=j \mod N \},
\end{align}

and let $J$ contain one representative of each binary cyclotomic coset $C_j$ modulo $N$ \cite{macwilliams}. Write $e_j=|C_j|$ and let $\beta_j$ be primitive in the field $\F_{2^{e_j}}$. The binary trace sequences are
\begin{equation}\label{eq:journal}
	F_{i,j}[m]=T_{e_j}^{(2)}\!\left(\beta_j^i\omega_N^{jm}\right),
	\quad\substack{j\in J,\;0\le i<e_j,\\0\le m<N,}
\end{equation}
where
\begin{equation}\label{eq:trace}
	T_e^{(2)}(x)=\sum_{\ell=0}^{e-1}x^{2^\ell}
\end{equation}
is the binary field trace. For the singleton coset $C_0$, let $\beta_0=1$.

These $N$ sequences constitute a basis of $\F_2^N$. We order the cyclotomic-coset representatives increasingly and, within each coset, the powers of $\beta_j$ increasingly. Denoting the resulting sequences by row vectors  $\mathbf{f}_1,\ldots,\mathbf{f}_N$, the ordered trace matrix is
\begin{equation}\label{eq:F}
	\mathbf{F}=\begin{bmatrix}\mathbf{f}_1\\\mathbf{f}_2\\\vdots\\\mathbf{f}_M\end{bmatrix},
	\qquad \mathbf{f}_r\in\F_2^n.
\end{equation}
An overall parity coordinate may be appended, giving $N$ independent rows of length $N+1$ that span the even-weight subspace. More generally, we write $\mathbf{F}\in\F_2^{M\times n}$, with $(M,n)=(N,N)$ or $(N,N+1)$. The field representation and row ordering are fixed in what follows.

\subsection{Subinterval-Parameterized Generator Matrix}
Let $\mathbf{F}$ have $M$ independent ordered rows. A selection of $t$ nonadjacent intervals is described by the integer design vector
\begin{equation}\label{eq:theta}
	\boldsymbol\theta=(t,a_1,b_1,\ldots,a_t,b_t),
\end{equation}
where $a_i$ and $b_i$ are the endpoints of interval $i$ and
\begin{equation}\label{eq:interval_constraints}
	1\le a_1\le b_1,\quad
	b_i+1<a_{i+1}\ (1\le i<t),\quad b_t\le M.
\end{equation}
These constraints yield an ordered collection of disjoint intervals, each separated from the next by at least one unselected row. Write
\begin{equation}\label{eq:R}
	\mathcal R(\boldsymbol\theta)
	=\bigcup_{i=1}^{t}\rr{a_i}{b_i},
\end{equation}
where $\rr{a}{b}$ denotes the integer indices from $a$ through $b$. The generator matrix is formed by stacking the corresponding row blocks:
\begin{equation}\label{eq:Gtheta}
	\mathbf{G}(\boldsymbol\theta)=
	\begin{bmatrix}
		\mathbf{F}_{a_1:b_1}\\\mathbf{F}_{a_2:b_2}\\\vdots\\\mathbf{F}_{a_t:b_t}
	\end{bmatrix},
\end{equation}
where $\mathbf{F}_{a:b}$ consists of rows $a$ through $b$ of $\mathbf{F}$. Since these rows are independent, the code dimension is
\begin{equation}\label{eq:dim}
	k=\sum_{i=1}^{t}(b_i-a_i+1),
\end{equation}
and the associated binary linear code is
\begin{equation}\label{eq:Ctheta}
	\mathcal C(\boldsymbol\theta)
	=\{\mathbf{uG}(\boldsymbol\theta):\mathbf{u}\in\F_2^k\}.
\end{equation}

Each feasible interval configuration selects a distinct row span in the fixed basis, although two such codes may be coordinate-equivalent. The interval lengths fix the dimension, and their endpoints determine the generator. The interval budget controls the size of the admissible family, as quantified in Section~\ref{sec:opt}.

\subsection{Sparse Linear Refinements}
The pure subinterval construction may be extended by a small number of linear combinations of trace-basis rows. Let the interval core contain $k_0$ rows, and introduce $h$ additional generators
\begin{equation}\label{eq:sparse}
	\mathbf{v}_j=\bigoplus_{r\in S_j}\mathbf{f}_r,
	\qquad |S_j|\le s,\quad 1\le j\le h,
\end{equation}
where each set $S_j$ specifies an XOR support. With $\boldsymbol\eta=(S_1,\ldots,S_h)$, the refined generator is
\begin{equation}\label{eq:Gref}
	\mathbf{G}(\boldsymbol\theta,\boldsymbol\eta)
	=\begin{bmatrix}\mathbf{G}(\boldsymbol\theta)\\\mathbf{v}_1\\\vdots\\\mathbf{v}_h\end{bmatrix}.
\end{equation}
If the appended vectors are independent modulo the interval core, its dimension is $k=k_0+h$. The pure subinterval family is recovered when $h=0$.

A restriction of a larger interval-generated parent can likewise be represented by an interval core and a few sparse combinations. Such a code need not arise from pure interval selection; we therefore keep the interval parameters $\boldsymbol\theta$ distinct from the refinement supports $\boldsymbol\eta$.

\section{Optimization of the Design Parameters}\label{sec:opt}
\subsection{Distance and Weight-Spectrum Objectives}
For a binary linear code $\mathcal C$, write
$A_w(\mathcal C)=|\{\mathbf{c}\in\mathcal C:\wt(\mathbf{c})=w\}|$ and
$d(\mathcal C)=\min_{\mathbf{c}\in\mathcal C\setminus\{0\}}\wt(\mathbf{c})$.
Let $\boldsymbol p=(\boldsymbol\theta,\boldsymbol\eta)$ denote an admissible design, with $\boldsymbol\eta$ omitted for pure interval selection, and let $\mathcal P_k$ impose the dimension and interval/refinement budgets. We first maximize the minimum distance:
\begin{equation}\label{eq:opt}
	d^\star=\max_{\boldsymbol p\in\mathcal P_k}
	d(\mathcal C_{\boldsymbol p}).
\end{equation}
Among designs attaining $d^\star$, we then minimize the weight-distribution coefficients lexicographically:
\begin{equation}\label{eq:ad_target}
	\boldsymbol p^\star\in
	\mathop{\arg\min}_{\substack{\boldsymbol p\in\mathcal P_k\\d(\mathcal C_{\boldsymbol p})=d^\star}}
	\big(A_{d^\star},A_{d^\star+1},\ldots,A_n\big).
\end{equation}
The coefficients in the second objective are evaluated for $\mathcal C_{\boldsymbol p}$. Thus a smaller leading multiplicity cannot compensate for a loss in minimum distance. The trace basis is fixed; only interval endpoints and, when enabled, sparse supports vary.

\subsection{Search-Space Reduction}
An unrestricted selection of $k$ rows from a full-row-rank basis of size $M$ yields $\binom{M}{k}$ distinct subspaces. Requiring exactly $t$ maximal subintervals reduces the count as follows.

\begin{proposition}\label{prop:count}
	The number of $k$-row selections comprising exactly $t$ maximal subintervals is
	\begin{equation}\label{eq:count}
		N_t(M,k)=\binom{k-1}{t-1}\binom{M-k+1}{t},
	\end{equation}
	where $1\le t\le\min\{k,M-k+1\}$.
\end{proposition}
\begin{proof}
	The positive lengths of the $t$ intervals form $\binom{k-1}{t-1}$ compositions of $k$. The $t-1$ internal gaps are positive, while the two end gaps may be empty. Allocating the remaining unselected rows gives $\binom{M-k+1}{t}$ possible placements. Each selected row set has a unique decomposition into maximal intervals.
\end{proof}

For at most $t_{\max}$ intervals, define the number of admissible selections and the reduction factor relative to unrestricted selection by
\begin{align}
	N_{\mathrm{int}}(M,k,t_{\max})
	&=\sum_{t=1}^{\min\{t_{\max},k,M-k+1\}}N_t(M,k),\label{eq:total_int}\\
	\Gamma(M,k,t_{\max})
	&=\frac{\binom{M}{k}}{N_{\mathrm{int}}(M,k,t_{\max})}.\label{eq:reduction}
\end{align}

\begin{table}[t]
	\centering
	\caption{Unrestricted and subinterval row selections for $M=127$, $k=32$.}
	\label{tab:search_reduction}
	\small\setlength{\tabcolsep}{3pt}
	\begin{tabular}{@{}lrr@{}}\toprule
		Selection & Row sets & Reduction factor\\\midrule
		Unrestricted & $1.108\times10^{30}$ & $1$\\
		At most $2$ intervals & $1.415\times10^{5}$ & $7.84\times10^{24}$\\
		At most $3$ intervals & $6.658\times10^{7}$ & $1.66\times10^{22}$\\
		At most $5$ intervals & $1.938\times10^{12}$ & $5.72\times10^{17}$\\\bottomrule
	\end{tabular}
\end{table}

For the length-$128$ constructions, $M=127$. Table~\ref{tab:search_reduction} compares several interval budgets at dimension $k=32$. In particular, five intervals reduce the number of candidates by
$\Gamma(127,32,5)\simeq5.72\times10^{17}$.
For fixed $t_{\max}$, the interval count is $\mathcal{O}(M^{2t_{\max}-1})$; in contrast, unrestricted selection is exponential when $k$ grows proportionally with $M$. These counts concern pure interval selections; sparse refinements add further candidates. Although the interval restriction is substantial, $1.938\times10^{12}$ candidates remain impractical to enumerate directly. The reduced search-space size should therefore not be confused with the cost of evaluating their distances and weight distributions.

\subsection{Spectrum Evaluation and Search Procedure}
For an interval core $\mathcal C_0$, let
\begin{equation}
	H_{\mathcal C_0}(\mathbf{v};w)=|\{\mathbf{c}\in\mathcal C_0:\wt(\mathbf{c}+\mathbf{v})=w\}|.
\end{equation}
If the appended generators $\mathbf{v}_1,\ldots,\mathbf{v}_h$ are independent modulo the core, the spectrum of the refined code satisfies
\begin{equation}\label{eq:coset}
	A_w(\mathcal C)=\sum_{a\in\F_2^h}
	H_{\mathcal C_0}\!\left(\sum_{j=1}^{h}a_j\mathbf{v}_j;w\right).
\end{equation}
Consequently an extension preserves distance $d_0$ exactly when each nonzero added coset has no words below $d_0$. This provides a direct filter for testing sparse supports.

For fixed $(k,t_{\max})$, feasible designs can be searched by enumerating interval compositions and placements when the budget is small. For larger budgets, neighboring designs are obtained by translating an interval or transferring selected rows between intervals, preserving both the separation constraints and the total dimension. Candidates are ranked first by minimum distance and then by leading weight coefficients. Where sparse refinements are permitted, each additional support is checked for rank and for low-weight words in its new cosets using~\eqref{eq:coset}. Final spectra can be computed by direct enumeration or by enumerating the dual and applying the MacWilliams identity~\cite{macwilliams}. The explicit constructions in Section~\ref{sec:c128} establish feasible parameters and reported spectra, but do not assert exhaustive optimization over all endpoints or arbitrary binary generators.

\section{Optimized Length-$128$ Trace Codes}\label{sec:c128}
\subsection{Common Trace Basis}
We construct four length-$128$ codes from the same parity-extended trace basis. Let
\begin{equation}\label{eq:field128}
	\F_{128}=\F_2[\alpha]/(\alpha^7+\alpha+1),\qquad \omega_{127}=\alpha,
\end{equation}
where $\alpha$ is primitive in $\F_{128}$. The eighteen nonzero binary cyclotomic cosets modulo $127$ each contain seven elements. Their representatives, in increasing order, are
\begin{equation}\label{eq:reps}
	\begin{split}
		(s_0,\ldots,s_{17})={}&(1,3,5,7,9,11,13,15,19,21,\\[-2pt]
		&23,27,29,31,43,47,55,63).
	\end{split}
\end{equation}
Following the trace representation, define the one-based rows
\begin{equation}\label{eq:trace128}
	\begin{aligned}
		\mathbf{E}_1&=\boldsymbol{1}_{128},\\
		\mathbf{E}_{2+7\ell+i}&=\big(T_7^{(2)}(\alpha^{i+ms_\ell})\big)_{m=0}^{126}\,\|\,0,
	\end{aligned}
\end{equation}
for $0\le\ell<18$ and $0\le i<7$, where $\|$ denotes concatenation. The first $127$ coordinates correspond to $\alpha^0,\ldots,\alpha^{126}$; the final coordinate is the overall parity bit. Thus $\mathbf{E}_1,\ldots,\mathbf{E}_{127}$ form an ordered basis of the even-weight subspace of $\F_2^{128}$. The vector $\mathbf{E}_{128}=(\boldsymbol{0}_{127},1)$ completes a basis of $\F_2^{128}$ but is not used below. Equation~\eqref{eq:trace128} specifies all $127$ selectable rows without requiring an explicit binary matrix. All four codes retain this row ordering.

\subsection{Explicit Code Constructions}
Table~\ref{tab:params} summarizes the interval and refinement budgets. The exact interval endpoints and additional generators are specified below.
\begin{table}[t]
	\centering
	\caption{Construction parameters of the four length-$128$ trace codes.}
	\label{tab:params}
	\small\setlength{\tabcolsep}{5pt}
	\begin{tabular}{@{}rrrrr@{}}\toprule
		$k$&Intervals $t$&Core $k_0$&Added $h$&Support $s$\\\midrule
		$23$&$3$&$22$&$1$&$2$\\
		$32$&$5$&$32$&$0$&--\\
		$96$&$3$&$92$&$4$&$4$\\
		$112$&$4$&$111$&$1$&$2$\\\bottomrule
	\end{tabular}
\end{table}

For dimensions $23$ and $32$, consider the common three-interval core
\begin{equation}\label{eq:r22}
	R_{22}=\rr{1}{8}\cup\rr{16}{22}\cup\rr{30}{36}.
\end{equation}
Equivalently the core can be represented as follows:
\begin{equation}\label{eq:core23}
	\mathcal{C}_0=\{(\epsilon+T^{(2)}_7(ax+bx^5+cx^9))_{x\in\F_{128}}:\epsilon\in\F_2,\ a,b,c\in\F_{128}\}.
\end{equation}
This is a $[128,22,48]$ code.
\subsubsection{Construction of the optimized $[128,23]$ code}
The admissible quotient directions in the specified $36$-dimensional parent are $\mathbf{v}(a,b)=(T^{(2)}_7(ax^3+bx^{21}))_{x\in\F_{128}}$, modulo $\mathcal{C}_0$. Multiplication of the evaluation coordinate by a nonzero field element preserves the core and each coset spectrum. The $2^{14}-1$ nonzero quotient vectors reduce to $129$ orbit representatives: $(1,0)$ and $(a,1)$ for every $a\in\F_{128}$. The second normalization is possible because $\gcd(21,127)=1$. Algorithm \ref{alg:c23} implements the search.
\begin{algorithm}[!t]
	\caption{Exact core-extension spectrum search ($k=23$)}
	\footnotesize
	\label{alg:c23}
	\begin{algorithmic}[1]
			\Require Generator $\mathbf{G}_0$ of $\mathcal{C}_0$; coset representatives $\mathcal V=\{\mathbf{v}(1,0)\}\cup\{\mathbf{v}(a,1):a\in\F_{128}\}$; target $d_0=44$
			\Ensure A generator attaining the smallest $A_{44}$ among the admissible orbit classes
			\State $A_{\rm best}\gets+\infty$, $G_{\rm best}\gets\varnothing$, $N_{\rm tested}\gets0$
			\ForAll{$\mathbf{v}\in\mathcal V$}
			\State $N_{\rm tested}\gets N_{\rm tested}+1$
			\State $m\gets128$, $a\gets0$
			\ForAll{$\mathbf{u}\in\F_2^{22}$}
			\State $w\gets\wt_H(\mathbf{u}\mathbf{G}_0+\mathbf{v})$
			\State $m\gets\min(m,w)$; \textbf{if} $w=44$ \textbf{then} $a\gets a+1$
			\EndFor
			\If{$m=44$ \textbf{and} $a<A_{\rm best}$}
			\State $(\mathbf{G}_{\rm best},A_{\rm best})\gets([\mathbf{G}_0;\mathbf{v}],a)$
			\EndIf
			\EndFor
			\State \Return $(\mathbf{G}_{\rm best},A_{\rm best},N_{\rm tested})$
\end{algorithmic}
\end{algorithm}
The $2^{22}$-word inner loop gives exactly the weight distribution of the new coset; $\mathcal{C}_0$ has no nonzero word below $48$. The stopping rule is exhaustion of all $129$ orbit representatives. The certificate finds no class with $m>44$ and exactly $29$ admissible classes: seven with $A_{44}=2432$, fourteen with $2688$, and eight with $2944$. The selected extension has $A_{44}=2432$ and is optimal within \emph{this fixed-parent one-dimensional extension family}, not among all binary $[128,23,44]$ codes. Running Algorithm \ref{alg:c23}, the following result is obtained: appending a support-two generator to this core yields
\begin{equation}\label{eq:g23}
	\mathbf{G}_{23}=\begin{bmatrix}
		(\mathbf{E}_r)_{r\in R_{22}}\\ \mathbf{E}_{11}\oplus \mathbf{E}_{66}
	\end{bmatrix}.
\end{equation}
The resulting code has parameters $[128,23,44]$ and $A_{44}=2432$. The additional row is independent of the interval core, so~\eqref{eq:g23} is a sparse refinement rather than a pure interval construction.

\subsubsection{Construction of the optimized $[128,32]$ code}

Let $\mathbf{G}_{36}$ be the independent rows of the $[128,36,36]$ parent indexed by
$[1\!:\!8]\cup[16\!:\!22]\cup[30\!:\!36]\cup[65\!:\!71]\cup[86\!:\!92]$.
The parent has $A_{36}=66\,040$. For its exact minimum-weight message set
$\mathcal L_{36}=\{\mathbf{u}\in\F_2^{36}:\wt_H(\mathbf{uG}_{36})=36\}$,
removing any four generators indexed by $S\subseteq\{1,\ldots,36\}$ produces
\begin{equation}\label{eq:delcount}
	A_{36}(\mathcal{C}_S)=\sum_{\mathbf{u}\in\mathcal L_{36}}\prod_{i\in S}(1-u_i),\quad |S|=4,
\end{equation}
where $\mathcal{C}_S$ is the span of the $32$ retained rows. Since $\mathcal{C}_S\subseteq \mathcal{C}_{36}$, its distance cannot fall below $36$. If $A_{36}(\mathcal{C}_S)>0$, its distance is exactly $36$; if $A_{36}(\mathcal{C}_S)=0$, its minimum distance must be evaluated separately and takes precedence over any distance-$36$ candidate.
\begin{algorithm}[!t]
	\caption{Exact four-row-deletion comparison ($k=32$)}
	\footnotesize
	\label{alg:c32}
	\begin{algorithmic}[1]
			\Require Ordered $36$-row parent $\mathbf{G}_{36}$ and its exact message set $\mathcal L_{36}$
			\Ensure Best distance-first $32$-row subcode among the $\binom{36}{4}$ deletions
			\State $(d_{\rm best},A_{\rm best})\gets(0,+\infty)$; $N_{\rm tested}\gets0$
			\ForAll{$S\subseteq\{1,\ldots,36\}$ with $|S|=4$, in lexicographic order}
			\State $\mathbf{G}_S\gets \mathbf{G}_{36}$ with rows $S$ deleted
			\State $a\gets\sum_{\mathbf{u}\in\mathcal L_{36}}\prod_{i\in S}(1-u_i)$
			\State $d\gets36$ \textbf{if} $a>0$; \textbf{otherwise} compute $(d,a)\gets(d(\mathcal{C}_S),A_{d(\mathcal{C}_S)}(\mathcal{C}_S))$ exactly
			\If{$d>d_{\rm best}$ \textbf{or} $(d=d_{\rm best}$ \textbf{and} $a<A_{\rm best})$}
			\State $(d_{\rm best},A_{\rm best},\mathbf{G}_{\rm best})\gets(d,a,\mathbf{G}_S)$
			\EndIf
			\State $N_{\rm tested}\gets N_{\rm tested}+1$
			\EndFor
			\State \Return $(\mathbf{G}_{\rm best},d_{\rm best},A_{\rm best},N_{\rm tested})$
\end{algorithmic}
\end{algorithm}
The search comprises precisely $\binom{36}{4}=58\,905$ candidates, and its stopping condition is exhaustion of these deletions. The retained construction has $d=36$ and $A_{36}=3640$. Equation~\eqref{eq:delcount} gives a direct way to reproduce the comparisons without enumerating $2^{32}$ codewords separately for every deletion. The retained search record gives this candidate count and minimum multiplicity; independent full enumeration confirms the selected generator spectrum. Running Algorithm \ref{alg:c32}, the following result is achieved: For dimension $32$, extend the selection to five intervals:
\begin{equation}\label{eq:r32}
	\begin{aligned}
		R_{32}&=R_{22}\cup\rr{65}{71}\cup\rr{86}{88},\\
		\mathbf{G}_{32}&=(\mathbf{E}_r)_{r\in R_{32}}.
	\end{aligned}
\end{equation}
This pure subinterval construction gives a $[128,32,36]$ code with $A_{36}=3640$. Both constructions for $k=23$ and $k=32$ contain the same $22$-row core; the resulting codes are not nested.

\subsubsection{Construction of the optimized $[128,96]$ code}
For dimension $96$, select the $92$-row core
\begin{equation}\label{eq:r92}
	R_{92}=\rr{1}{50}\cup\rr{58}{92}\cup\rr{100}{106}
\end{equation}
and append
\begin{equation}\label{eq:96}
	\begin{aligned}
		\mathbf{v}_1&=\mathbf{E}_{114},\\
		\mathbf{v}_2&=\mathbf{E}_{51}\oplus \mathbf{E}_{54}\oplus \mathbf{E}_{117}\oplus \mathbf{E}_{119},\\
		\mathbf{v}_3&=\mathbf{E}_{54}\oplus \mathbf{E}_{56}\oplus \mathbf{E}_{118},\\
		\mathbf{v}_4&=\mathbf{E}_{55}\oplus \mathbf{E}_{56}\oplus \mathbf{E}_{116}.
	\end{aligned}
\end{equation}
With $\mathbf{G}_{96}=[(\mathbf{E}_r)_{r\in R_{92}};\mathbf{v}_1;\ldots;\mathbf{v}_4]$, the resulting code has parameters $[128,96,10]$ and $A_{10}=93824$.

\subsubsection{Construction of the optimized $[128,112]$ code}
For dimension $112$, take the four-interval core
\begin{equation}\label{eq:r111}
	R_{111}=\rr{1}{1}\cup\rr{3}{8}\cup\rr{10}{92}\cup\rr{100}{120}
\end{equation}
and append $\mathbf{E}_2\oplus \mathbf{E}_9$. Equivalently, starting from the $113$-row parent $\rr{1}{92}\cup\rr{100}{120}$, replace $\mathbf{E}_2$ and $\mathbf{E}_9$ by their sum. The resulting $[128,112,6]$ code has $A_6=169064$. In the parent trace coordinates, this restriction imposes the single relation $u_2=u_9$.

The row indices and XOR supports above specify all four generators without further transformations. Their ranks follow from independence of the trace basis and of the appended supports modulo each interval core. The reported weight coefficients were obtained by enumeration in the code or its dual, with dual coefficients transformed by the MacWilliams identity~\cite{macwilliams} for dimensions $96$ and $112$. All four codes are formed directly from the parity-extended basis, without subsequent shortening or puncturing.

\subsection{Weight-Spectrum Comparison}
Table~\ref{tab:bklc} compares the trace codes with the evaluated representatives returned by \texttt{BKLC(GF(2),128,k)} in Magma~\cite{magma}. For $k=32$, the code table~\cite{grassl} traces the $[128,32,36]$ construction to a $[127,36,35]$ cyclic code. Parity extension produces $[128,36,36]$, from which a $32$-dimensional subcode is selected. The table lists $36$ as a lower bound and $46$ as an upper bound on the best possible distance. Our $[128,32,36]$ generator instead selects five trace-basis intervals; the $A_{36}$ benchmark is the evaluated Magma representative. All four trace codes match their evaluated BKLC distances and have fewer minimum-weight codewords.
\begin{table}[t]
	\centering
	\caption{Minimum-weight multiplicities of length-$128$ codes.}
	\label{tab:bklc}
	\small\setlength{\tabcolsep}{5pt}
	\renewcommand{\arraystretch}{0.94}
	\begin{tabular}{@{}ccrrr@{}}
		\toprule
		\multirow{2}{*}{$k$} & \multirow{2}{*}{$d$} & \multicolumn{2}{c}{$A_d$} & \multirow{2}{*}{Reduction (\%)} \\
		\cmidrule(lr){3-4}
		&&\multicolumn{1}{c}{BKLC}&\multicolumn{1}{c}{Trace}&\\
		\midrule
		$23$ & $44$ & $28\,077$ & $2\,432$ & $91.34$\\
		$32$ & $36$ & $20\,576$ & $3\,640$ & $82.31$\\
		$96$ & $10$ & $710\,400$ & $93\,824$ & $86.79$\\
		$112$ & $6$ & $328\,254$ & $169\,064$ & $48.50$\\
		\bottomrule
	\end{tabular}
\end{table}
The largest multiplicity reduction is $91.3\%$ at dimension $23$. These are comparisons with the evaluated BKLC representatives, not proofs of globally minimal multiplicity. Equations~\eqref{eq:trace128}--\eqref{eq:r111} and the listed sparse supports specify every generator row.

\begin{figure*}[t]
	\centering
	\includegraphics[width=\textwidth]{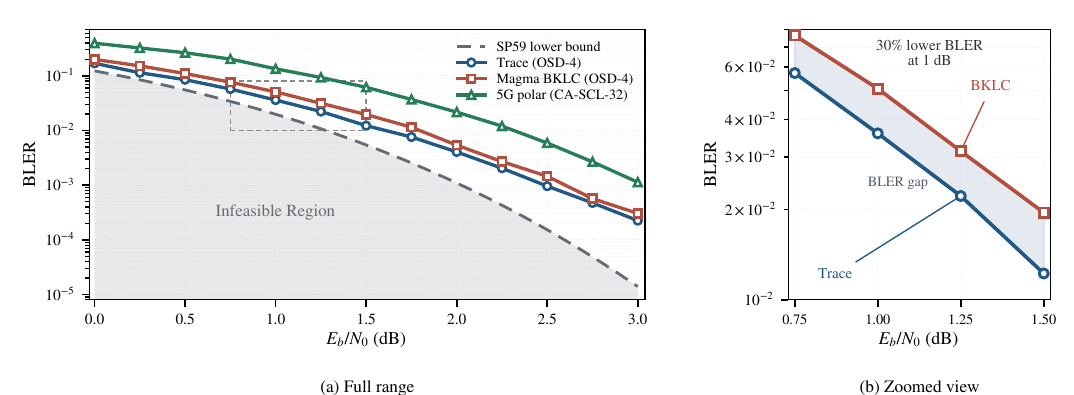}
	\vspace{-5mm}
	\caption{BLER of length-$128$ codes with $32$ information bits over BPSK/AWGN. (a) Full range. (b) Trace--BKLC BLER separation at $0.75$--$1.5$ dB (OSD-$4$).}
	\label{fig:bler}
\end{figure*}

\subsection{Complexity} Algorithm \ref{alg:c23} uses $129$ evaluations for $2^{22}$ coset-words; with $b$-bit packed codewords its cost is $\mathcal{O}(129\times 2^{22}\lceil128/b\rceil)$. Given $\mathcal L_{36}$, Algorithm \ref{alg:c32} uses at most $58\,905|\mathcal L_{36}|$ four-bit membership tests, plus exact distance tests if $A_{36}=0$. Constructing $\mathcal L_{36}$ is a separate finite exact-spectrum task, using either parent-code enumeration or algebraic orbit counts. The $k=96$ construction appends four specified quotient generators to a $92$-row BCH core; the $k=112$ construction imposes one specified two-coordinate parent-message constraint. Their generator matrices and spectral values are exact, but complete candidate logs for those restricted searches are not retained, so no exhaustive-optimality or numerical search-budget claim is made for them.

\section{Block Error Performance}\label{sec:per}
We compare the $[128,32,36]$ trace code with the evaluated $[128,32,36]$ Magma best-known linear code (BKLC) representative and a 5G New Radio (NR) polar code. All use coherent binary phase-shift keying (BPSK) over additive white Gaussian noise (AWGN), with $32$ information bits and $128$ transmitted symbols. The trace and BKLC constructions use order-$4$ ordered-statistics decoding (OSD-$4$)~\cite{osd}. After choosing a most-reliable information set by Gaussian elimination, the order-$4$ test-pattern set contains $\sum_{a=0}^4\binom{32}{a}=41449$ patterns, with candidate decisions based on the channel metric. Using the conventional mapping $\{0, 1\} \longrightarrow \{+1,-1\}$ noise variance is
\begin{equation}
	\sigma^2=\frac{1}{2R\gamma_b},\qquad R=\frac{32}{128}=\frac14,
\end{equation}
where $\gamma_b=E_b/N_0$ is on a linear scale, $E_b$ is the average energy per information bit and $N_0/2=\sigma^2$ is the two-sided noise power spectral density.

Denote the exact error count by $e$ and the number of transmitted blocks $N$ at each $E_b/N_0$. Each run stops on observing $r=500$ errors ($0$--$2.5$ dB) or $r=250$ errors ($2.75$--$3$ dB). Thus the point estimate is $\widehat p=e/N=r/N$, but the sample size is random rather than fixed.

For comparison with the conventional fixed-$N$ binomial analysis, define $\widehat p=e/N$, $z=\Phi^{-1}(0.975)=1.959963984$ and $q=z^2/N$. Wilson's two-sided $95\%$ score interval $a\pm b =(a-b,a+b)$, obtained by solving $(\widehat p-p)^2\le z^2p(1-p)/N$ for $p$, is \cite{wil}
\begin{equation}\label{eq:wilson}
\frac{\widehat p+q/2}{1+q}\pm \frac{z}{1+q}\sqrt{\frac{\widehat p(1-\widehat p)}{N}+\frac{z^2}{4N^2}}.
\end{equation}
This is the Wilson formula for a fixed number of independent Bernoulli trials. Because the experiment instead fixes the number of errors, we report the following \emph{exact inverse-sampling} interval as the primary uncertainty interval.

If $N$ is the number of trials required to observe the $r$th block error, its negative-binomial probability mass function is \cite{zou}
\begin{equation}\label{eq:nbpmf}
\Pr_p\{N=n\}=\binom{n-1}{r-1}p^r(1-p)^{n-r},\qquad n\ge r.
\end{equation}
Let $Q_{\rm Beta}(u;a,b)$ denote the $u$-quantile of $\mathrm{Beta}(a,b)$. Using $\Pr_p\{N\le n\}=\Pr_p\{\mathrm{Bin}(n,p)\ge r\}$ and $\Pr_p\{N\ge n\}=\Pr_p\{\mathrm{Bin}(n-1,p)\le r-1\}$, inversion of these two exact tail probabilities yields the equal-tailed $100(1-\alpha)\%$ interval \cite{zou}
\begin{align}\label{eq:nbci}
p_L=Q_{\rm Beta}(\alpha/2;r,n-r+1),\nonumber \\
p_U=Q_{\rm Beta}(1-\alpha/2;r,n-r),\quad \alpha=0.05.
\end{align}
The upper endpoint is set to one when $n=r$; all recorded runs satisfy $n>r$. These intervals have at least the nominal pointwise coverage under independent block-error trials and the stated stopping mechanism. Equation~\eqref{eq:wilson} remains useful for comparison but is not presented as an exact stopped-sampling interval.

The polar benchmark follows the 3GPP NR uplink-control-information construction~\cite{ts38212} with $32$ payload bits, the $11$-bit cyclic redundancy check (CRC), and the prescribed reliability sequence. The CRC polynomial is $D^{11}+D^{10}+D^9+D^5+1$. There are $43$ nonfrozen polar input positions, no parity-check bits, and no puncturing or shortening. The rate-matching permutation is absorbed into coordinate labeling, with the corresponding inverse permutation understood at the decoder; this preserves the i.i.d. AWGN performance. The polar code is decoded with \emph{CRC-aided successive-cancellation list decoding (CA-SCL), list size 32}~\cite{niu_chen,talvardy}. The implementation uses min-sum log-likelihood updates and selects a CRC-valid list path. Alternative likelihood-ordered noise-guessing decoders, including $q$-ary GRAND~\cite{qgrand}, are not evaluated. The comparison does not imply equal decoding complexity or maximum-likelihood performance.
For a code of length $n$ with $2^k$ equiprobable equal-energy signals, the Shannon 1959 sphere-packing (SP59) lower bound~\cite{shannon59,sason06} is the probability that the received vector lies outside a circular cone of half-angle $\theta$. The cone is fixed by
\begin{equation}\label{eq:cone}
	\frac{\int_0^\theta(\sin\phi)^{n-2}\,\mathrm{d}\phi}
	{\int_0^\pi(\sin\phi)^{n-2}\,\mathrm{d}\phi}=2^{-k}.
\end{equation}
An equivalent numerically stable one-dimensional evaluation is
\begin{equation}\label{eq:sp59}
	P_{\mathrm{SP59}}={}\Phi(-\lambda)+\int_0^\infty
		\varphi(u-\lambda)\times \overline F_{\chi^2_{n-1}}\!\left(u^2\tan^2\theta\right)\,\mathrm{d}u,
\end{equation}
where $\lambda=\sqrt{2k\gamma_b}$, $\Phi$ and $\varphi$ are the standard Gaussian cumulative distribution function and density, and $\overline F_{\chi^2_{n-1}}$ is the survival function of a chi-square variable with $n-1$ degrees of freedom. We evaluate~\eqref{eq:cone}--\eqref{eq:sp59} at $(n,k)=(128,32)$, giving $\theta=59.0683^\circ$.

Figure~\ref{fig:bler}(a) shows direct Monte Carlo estimates at $13$ $E_b/N_0$ values from $0$ to $3$~dB, spaced by $0.25$~dB. Each code/SNR estimate contains $500$ observed block errors through $2.5$~dB and $250$ at $2.75$ and $3$~dB. Independent batches were pooled by their frame and error counts; lines join the measured points without fitting. The shaded region below SP59 is excluded by the converse bound. The zoom in Fig.~\ref{fig:bler}(b) shows the measured BLER separation between trace and BKLC at $0.75$--$1.5$~dB. At $1$~dB, trace and BKLC have BLERs of $0.0360$ and $0.0508$, respectively, a reduction of approximately $30\%$ under the same OSD-$4$ decoder. The reduction remains $26.0\%$ at $3$~dB, where their measured BLERs are $2.25\times10^{-4}$ and $3.04\times10^{-4}$. Both outperform the evaluated 5G polar construction with CA-SCL-$32$ in this experiment. These results depend on the specified decoders and are not claims of maximum-likelihood coding gain.
\section{Conclusion}\label{sec:con}
We have developed a structured approach to binary trace-code design through the selection of subintervals from an ordered trace basis. The interval boundaries provide a compact set of design parameters, substantially reducing the search space while allowing the minimum distance and low-weight spectrum to be optimized. Sparse linear combinations offer further refinement when needed. Four explicit length-$128$ constructions attain the minimum distances of their corresponding Magma BKLC representatives while reducing the multiplicities of minimum-weight codewords by $48.5$--$91.3\%$. The $[128,32,36]$ code, constructed entirely through interval selection, also achieves approximately $30\%$ lower BLER at $1$~dB under identical OSD-$4$ decoding. These results show that an effective, structured selection of trace sequences can yield substantial improvements in both weight spectra and decoding performance without sacrificing minimum distance.
\balance

\end{document}